\documentclass[aps,prfluids,reprint,onecolumn,superscriptaddress,tightenlines,11pt,longbibliography]{revtex4-2}
\usepackage{amsmath}
\usepackage{amssymb}
\usepackage{bm}
\usepackage{stmaryrd}
\usepackage{mathrsfs}
\usepackage{commath}
\usepackage{graphicx}
\usepackage[colorlinks=true,linkcolor=black,citecolor=black]{hyperref}

\newcommand{\bnabla}{\bm{\nabla}}
\newcommand{\chibold}{\bm{\chi}}
\newcommand{\xibold}{\bm{\xi}}
\newcommand{\rbold}{\mathbf{r}}
\newcommand{\vel}{\mathbf{u}}
\newcommand{\f}{\mathbf{f}}
\newcommand{\unitNormal}{\mathbf{n}}
\newcommand{\Gbold}{\mathbf{G}}
\newcommand{\Kbold}{\mathbf{K}}
\newcommand{\btaus}{\bm{\tau}_s}
\newcommand{\dS}{\dif S(\xibold)}
\newcommand{\jump}[1]{\llbracket #1 \rrbracket}
\newcommand{\CaE}{Ca_E}
\newcommand{\Bqk}{Bq_\kappa}
\newcommand{\Bqm}{Bq_\mu}

\begin{document}

\title{Finite electrohydrodynamic deformation of drops with viscous interfaces}

\author{Ali G\"urb\"uz}
\affiliation{Department of Mechanical Engineering, Santa Clara University, Santa Clara, CA 95053, USA}
\affiliation{Department of Mathematics, Towson University, Towson, Maryland, 21252, USA}
\author{Debasish Das}
\affiliation{Department of Mathematics and Statistics, University of Strathclyde, Glasgow G1 1XH, United Kingdom}
\author{Y. N. Young}
\affiliation{Department of Mathematical Sciences, New Jersey Institute of Technology, Newark, New Jersey, 07102, USA}
\author{Herve Nganguia}
\affiliation{Department of Mathematics, California Polytechnic State University, San Luis Obispo, CA 93407-0403, USA}
\author{On Shun Pak}
\email[Email address for correspondence: ]{opak@scu.edu}
\affiliation{Department of Mechanical Engineering, Santa Clara University, Santa Clara, CA 95053, USA}

\begin{abstract}
The deformation of a liquid drop by an electric field is a longstanding problem in interfacial fluid mechanics. In many natural and engineered systems, fluid interfaces carry adsorbed proteins, lipids, polymers, or colloidal particles and can sustain appreciable interfacial viscous stresses. The present work represents a first step toward a systematic numerical investigation of the effects of surface shear and dilatational viscosities on the electrohydrodynamics of drops undergoing finite deformation. We couple the Taylor--Melcher leaky-dielectric model with the Boussinesq--Scriven constitutive equation for the interface and solve the resulting electrohydrodynamic problem using a three-dimensional spectral boundary integral method. We benchmark our numerical approach against existing small-deformation theory for viscous interfaces and previous numerical simulations of clean drops. We then extend the investigation to the finite-deformation regime, where nonlinear coupling among drop shape, electric stresses, and interfacial flow becomes significant. Three canonical configurations are considered: prolate drops with equator-to-pole circulation, prolate drops with pole-to-equator circulation, and oblate drops. Across these configurations, we examine the individual and combined effects of the two surface viscosities on drop deformation. Our results reveal the distinct roles of surface shear and dilatational viscosities in regulating electrohydrodynamic circulation and drop deformation. We further examine the extent to which the physical mechanisms identified through small-deformation theory can account for the observed behavior at finite deformations.
\end{abstract}

\maketitle

\section{Introduction}
\label{Sec:Introduction}

The deformation of a liquid drop by an electric field is a longstanding and
important problem in interfacial fluid mechanics. Electric fields can atomize
liquids into fine charged sprays through the formation of Taylor cones
\citep{delaMora2007}, drive drop generation and manipulation in microfluidic
devices and inkjet-printing technologies \citep{Basaran2013, Anna2016}, and
promote the coalescence of water drops dispersed in crude oil, as exploited in
industrial electro-demulsification \citep{EowGhadiri2002}. Although these
applications span very different length and time scales, the underlying
physical process is similar: an applied electric field polarizes the drop,
Maxwell stresses act at the fluid--fluid interface, and the resulting
electrohydrodynamic stresses drive interfacial motion and deformation.
Broader perspectives on electrically driven interfacial flows are provided by
\citet{Papageorgiou2019} and \citet{Vlahovska2019}.

For weakly conducting liquids, the standard description is the
Taylor--Melcher leaky-dielectric model
\citep{Taylor1966, Melcher1969, Saville1997}. The bulk liquids remain
electroneutral to leading order, while the mismatch in their electrical
properties produces free charge at the interface. The tangential electric
field acts on this interfacial charge and generates a tangential electrical
stress, which in turn drives circulatory flows inside and outside the drop.
Taylor's classical theory showed that the viscous stresses associated with
this circulation can substantially modify the deformation produced by the
normal Maxwell stress and, depending on the electrical and viscous property
ratios, can lead to either prolate or oblate shapes \citep{Taylor1966}.
Experiments subsequently confirmed the principal predictions of the theory
\citep{TorzaCoxMason1971, VizikaSaville1992}, while higher-order
small-deformation theories extended the description beyond the leading
weak-field limit \citep{Ajayi1978, DasSaintillan2017jfm}. Numerical studies
have further resolved strongly deformed drops and nonlinear branches of steady
solutions \citep{Sherwood1988, LacHomsy2007}. More complete descriptions retaining transient charge relaxation
and surface-charge convection, including three-dimensional
small-deformation theory, have demonstrated the importance of these
effects \citep{Lanauze2015, Sengupta2017, DasSaintillan2017,
DasSaintillan2021}. A derivation of
the Taylor--Melcher model from an electrodiffusion description, clarifying the
asymptotic conditions under which surface-charge convection is retained or
neglected, was provided by \citet{MoriYoung2018}.

Most studies of drop electrohydrodynamics nevertheless treat the interface as
clean, with a uniform interfacial tension and no intrinsic surface rheology.
In many natural and engineered systems, fluid interfaces carry adsorbed proteins, lipids, polymers, or colloidal particles and can sustain appreciable viscous stresses
along the interface \citep{FullerVermant2012, Langevin2014,
Manikantan2020}. The simplest constitutive description of such an interface is
the Boussinesq--Scriven model \citep{Boussinesq1913, Scriven1960,
Edwards1991}, which treats the interface as a two-dimensional Newtonian
viscous fluid and endows it with independent surface shear and dilatational
viscosities. The former resists deviatoric surface deformation, that is, changes
in the shape of surface elements at constant area, whereas the latter resists
changes in their area. Their importance relative to
bulk viscous stresses increases as the characteristic drop size decreases,
and measured surface viscosities span a broad range across different
interfacial compositions \citep{FullerVermant2012, Hermans2014,
Manikantan2020}. The present study is motivated particularly by the role of surface viscosity in the dynamics of interfaces carrying protein, lipid, polymer, or particle layers.

Here we isolate the intrinsic surface-viscous response by assuming constant
surface shear and dilatational viscosities together with a uniform equilibrium
interfacial tension. This modeling choice should be distinguished from
Marangoni stresses arising from spatial variations of interfacial
tension \citep{HaYang1995, TeigenMunkejord2010, Nganguia2019, Nganguia2021, McDougall2026}. The effects of surfactant transport and solubility on
electrohydrodynamic drop deformation and circulation have been
investigated previously \citep{Nganguia2019, Nganguia2021},
but are not included in the present model. The Boussinesq--Scriven description used
here is therefore intended for situations where intrinsic surface-viscous
stresses are important while surface-tension gradients are negligible. More
generally, both effects may coexist and would then need to be retained
simultaneously \citep{Manikantan2020}.

Surface viscosity is known to modify drop deformation and orientation in
external flows \citep{Flumerfelt1980, Gounley2016}, the rheology of dilute
emulsions \citep{Narsimhan2018}, and the conditions and dynamics associated
with breakup and pinch-off \citep{SinghNarsimhan2020, Herrada2022,
PonceTorres2017, MartinezCalvo2018, Wee2020, Wee2021}. Its role in
electrohydrodynamic deformation has received considerably less attention.
\citet{MandalChakraborty2017} developed a small-deformation theory for a
leaky-dielectric drop with a Boussinesq--Scriven interface, providing
first-order predictions for the effects of surface shear and dilatational
viscosities.
\citet{Han2022} considered a surfactant-covered  conducting drop and showed that dilatational viscosity slows its approach to the steady shape.
More recently, \citet{Nganguia2023} considered finite
deformations of axisymmetric prolate drops with surface viscosity over a broad
range of interfacial rheological parameters, while constraining the drop shape
to remain spheroidal. These studies demonstrate that surface viscosity can
substantially alter the electrohydrodynamic response, including through the
combined action of the two viscosities, but leave open how they act when the
evolving drop shape is resolved without imposing a spheroidal constraint and
how their effects extend to oblate drops.

In this work, we address these questions using a spectral boundary integral
method where the drop shape evolves freely and the surface shear and
dilatational viscosities can be varied independently. The method is fully
three-dimensional, although the uniform-field solutions considered here
remain axisymmetric. The surface-viscous stresses are
incorporated through the Boussinesq--Scriven constitutive equation and treated
implicitly in the hydrodynamic solve. We first validate the method
against the small-deformation predictions of \citet{MandalChakraborty2017}.
We then examine three parameter sets representing distinct
electrohydrodynamic regimes in the classification of \citet{LacHomsy2007}: a
prolate drop with equator-to-pole interfacial flow (type $\mathrm{PR}_\text{A}$), a prolate drop with pole-to-equator interfacial flow (type $\mathrm{PR}_\text{B}$), and
an oblate drop, for which the interfacial flow is also directed from the poles
towards the equator. We numerically investigate how surface viscosities influence the electrohydrodynamic deformation of prolate and oblate drops across these regimes, providing insight into the physical mechanisms underlying the observed trends.

This paper is organized as follows. In Sec.~II, we formulate the electrohydrodynamic problem, presenting the governing equations for the leaky-dielectric model, fluid flow, and Boussinesq--Scriven viscous interface model. In Sec.~III, we describe the numerical method based on a three-dimensional spectral boundary integral formulation. In Sec.~IV, we examine the individual and combined effects of surface shear and dilatational viscosities on finite drop deformations across different electrohydrodynamic regimes. We interpret the observed trends in terms of the interfacial traction balance and compare them with predictions from the established small-deformation theory. Finally, in Sec.~V, we conclude with remarks on the main findings, limitations of the present study, and potential directions for future work.

\section{Problem formulation}
\label{Sec:Formulation}

\begin{figure}
	\centering
	\includegraphics[width=0.45\textwidth]{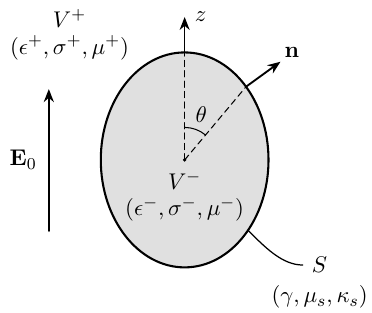}
	\caption{Schematic of a viscous drop suspended in an unbounded
immiscible liquid and subjected to a uniform DC electric
field $\mathbf{E}_0=E_0\mathbf{e}_z$. The interior ($V^-$)
and exterior ($V^+$) fluids are characterized by
permittivities $\epsilon^\pm$, conductivities $\sigma^\pm$,
and viscosities $\mu^\pm$. The drop interface $S$, with
outward unit normal $\mathbf{n}$, has a uniform equilibrium
interfacial tension $\gamma$, surface shear viscosity
$\mu_s$, and surface dilatational viscosity $\kappa_s$.}
	\label{fig:problemstatement}
\end{figure}

We consider an initially spherical drop of an incompressible Newtonian liquid with radius $a$, suspended in a second, unbounded Newtonian liquid (Fig.~\ref{fig:problemstatement}). The drop occupies $V^-$, the surrounding fluid occupies $V^+$, and $S$ denotes their common interface with unit normal $\unitNormal$ directed into the exterior fluid. Superscripts $-$ and $+$ denote quantities in the interior and exterior fluids. The applied electric field is $\mathbf{E}_0=E_0\mathbf{e}_z$. We write $r$ for the distance from the centroid of the drop and $\theta$ for the polar angle measured from the $+z$-axis. The two fluids have permittivities $\epsilon^\pm$, conductivities $\sigma^\pm$, and dynamic viscosities $\mu^\pm$. The interface has a uniform equilibrium tension $\gamma$ and constant surface shear and dilatational viscosities $\mu_s$ and $\kappa_s$.

\subsection{Governing equations}
\label{Sec:Formulation_Dimensional}

\subsubsection{Leaky-dielectric model}
\label{Sec:Formulation_Electric}

In the Taylor--Melcher leaky-dielectric model \citep{Taylor1966, Melcher1969, Saville1997}, the bulk fluids are electroneutral, so the electric potentials $\varphi^\pm$ satisfy Laplace's equation,
\begin{equation}
    \nabla^2\varphi^\pm=0\quad\text{in }V^\pm.
    \label{eq:DimensionalElectricPotential}
\end{equation}
Far from the drop, the electric field tends to the applied field, $\varphi^++E_0r\cos\theta\longrightarrow0$ as $r\to\infty$. Throughout, $\jump{\cdot}\equiv(\cdot)^+-(\cdot)^-$ denotes the jump of a quantity across the interface, exterior minus interior. The electric fields are $\mathbf{E}^\pm=-\bnabla\varphi^\pm$, and the potential is continuous across the interface, $\jump{\varphi}=0$. On the interface, $E_n^\pm=\unitNormal\cdot\mathbf{E}^\pm$ are the normal components of the field on the two sides, and $\mathbf{E}_t=\mathbf{P}\cdot\mathbf{E}^\pm$ is its tangential component, which is the same on both sides because $\varphi$ is continuous. Here $\mathbf{P}=\mathbf{I}-\unitNormal\unitNormal$, with $\mathbf{I}$ the identity tensor, projects vectors onto the plane tangent to the interface. The difference in electrical properties allows a free surface-charge density
\begin{equation}
    q=\jump{\epsilon E_n}=\epsilon^+E_n^+-\epsilon^-E_n^-.
    \label{eq:SurfaceCharge}
\end{equation}

The surface charge obeys a conservation law that accounts for charge accumulation, transport by the surface flow, and Ohmic conduction from the bulk fluids \citep{Saville1997, Vlahovska2019, das2013electrohydrodynamic}:
\begin{equation}
    \frac{\mathrm{D}q}{\mathrm{D}t}+q\,\bnabla_s\cdot\vel
    +\jump{\sigma E_n}=0\qquad\text{on }S,
    \label{eq:DimensionalChargeBalance}
\end{equation}
where $\vel$ is the fluid velocity at the interface (Sec.~\ref{Sec:Formulation_Hydro}), $\mathrm{D}/\mathrm{D}t$ is the material derivative following a point of the interface, $\bnabla_s(\cdot)=\bnabla(\cdot)\,\mathbf{P}$ is the surface gradient, and $\bnabla_s\cdot$ is the surface divergence. In this study, we consider the limit of vanishing electric Reynolds number $Re_E$, defined in Sec.~\ref{Sec:Formulation_Parameters}. In this limit, charge accumulation and the convection of surface charge by the interfacial flow are negligible, and only Ohmic conduction remains, so the normal electric current is continuous across the interface:
\begin{equation}
    \jump{\sigma E_n}=\sigma^+E_n^+-\sigma^-E_n^-=0\qquad\text{on }S.
    \label{eq:DimensionalConduction}
\end{equation}

The electric field exerts the Maxwell stress $\mathbf{T}^{E,\pm}=\epsilon^\pm\left(\mathbf{E}^\pm\mathbf{E}^\pm-\tfrac12|\mathbf{E}^\pm|^2\mathbf{I}\right)$. We write $\f^{E,\pm}=\mathbf{T}^{E,\pm}\cdot\unitNormal$ for the electric traction on each side of the interface. Using the continuity of $\mathbf{E}_t$, its jump, which is the net electric force per unit area on the interface, is
\begin{equation}
    \jump{\f^E}=q\,\mathbf{E}_t
    +\frac12\jump{\epsilon\big(E_n^2-|\mathbf{E}_t|^2\big)}\unitNormal.
    \label{eq:MaxwellTraction}
\end{equation}
The first term is the tangential electric traction, which drives the interfacial circulation; the second is the normal electric traction.

\subsubsection{Stokes flow and the viscous interface}
\label{Sec:Formulation_Hydro}

At the small fluid Reynolds numbers considered here, inertia is negligible, and the velocities $\vel^\pm$ and pressures $p^\pm$ satisfy
\begin{equation}
    -\bnabla p^\pm+\mu^\pm\nabla^2\vel^\pm=\mathbf{0},\qquad
    \bnabla\cdot\vel^\pm=0\qquad\text{in }V^\pm.
    \label{eq:DimensionalStokes}
\end{equation}
The interfacial velocity is continuous, the ambient fluid is quiescent far from the drop, and the interface moves with the normal fluid velocity. Writing $\xibold$ for a point on the interface, the kinematic conditions are
\begin{equation}
    \jump{\vel}=\mathbf{0},\qquad
    \frac{\partial\xibold}{\partial t}\cdot\unitNormal
    =\vel\cdot\unitNormal\quad\text{on }S,
    \qquad \vel^+\longrightarrow\mathbf{0}\quad\text{as }r\to\infty.
    \label{eq:DimensionalKinematics}
\end{equation}
The hydrodynamic stress tensor in each fluid is $\mathbf{T}^{H,\pm}=-p^\pm\mathbf{I}+\mu^\pm\big[\bnabla\vel^\pm+(\bnabla\vel^\pm)^{\rm T}\big]$, and $\f^{H,\pm}=\mathbf{T}^{H,\pm}\cdot\unitNormal$ is the hydrodynamic traction on each side of the interface. The interfacial traction balance is
\begin{equation}
    \jump{\f^H}+\jump{\f^E}
    =2\gamma H\unitNormal-\bnabla_s\cdot\btaus,
    \label{eq:TractionBalance}
\end{equation}
where $H$ is the mean curvature ($H=1/a$ on the initial sphere) and $\btaus$ denotes the surface-viscous stress.

We use the Boussinesq--Scriven constitutive equation to model the interface as a two-dimensional Newtonian viscous fluid \citep{Boussinesq1913, Scriven1960, Edwards1991, Manikantan2020}:
\begin{equation}
    \btaus=2\mu_s\mathbf{D}_s^d
    +\kappa_s(\bnabla_s\cdot\vel)\mathbf{P},
    \label{eq:BoussinesqScriven}
\end{equation}
where $\mathbf{D}_s=\big[\mathbf{P}\,\bnabla_s\vel+(\bnabla_s\vel)^{\rm T}\mathbf{P}\big]/2$, with $(\bnabla_s\vel)_{ij}=(\partial u_i/\partial x_k)\,P_{kj}$, is the surface rate-of-deformation tensor and $\mathbf{D}_s^d=\mathbf{D}_s-(\bnabla_s\cdot\vel)\mathbf{P}/2$ is its traceless, or deviatoric, part.
For a material surface element, which moves with the interface, the surface divergence is the relative rate of change of its area $\mathrm{d}A$,
\begin{equation}
    \bnabla_s\cdot\vel
    =\frac{1}{\mathrm{d}A}\frac{\mathrm{D}(\mathrm{d}A)}{\mathrm{D}t}.
    \label{eq:SurfaceDilationRate}
\end{equation}
The first term in \eqref{eq:BoussinesqScriven} resists deviatoric surface deformation and the second the dilatation of surface elements. The surface-viscous force per unit interfacial area, $\bnabla_s\cdot\btaus=\f^\mu+\f^\kappa$, is the sum of the shear viscous force $\f^\mu=2\mu_s\bnabla_s\cdot\mathbf{D}_s^d$ and the dilatational viscous force $\f^\kappa=\kappa_s\bnabla_s\cdot\big[(\bnabla_s\cdot\vel)\mathbf{P}\big]$.

Using the identity $\bnabla_s\cdot(g\mathbf{P})=\bnabla_s g-2Hg\,\unitNormal$, valid for any scalar field $g$ on the interface,
\begin{equation}
    \f^\kappa=\kappa_s\big[\bnabla_s(\bnabla_s\cdot\vel)
    -2H(\bnabla_s\cdot\vel)\unitNormal\big].
    \label{eq:DynamicTension}
\end{equation}
Dilatational viscosity thus acts like an additional, spatially varying isotropic tension $\kappa_s\bnabla_s\cdot\vel$ that depends on the local rate of dilation. It is not an equilibrium tension or an elastic modulus, and it persists on a steady shape, because surface elements keep circulating and locally expand or compress.

\subsection{Nondimensionalization and dimensionless groups}
\label{Sec:Formulation_Parameters}

Following \citet{LacHomsy2007} and \citet{MandalChakraborty2017}, we use the drop radius $a$ as the length scale, the applied field $E_0$ as the electric-field scale, and $\epsilon^+E_0^2$ as the bulk stress and pressure scales. The resulting velocity and time scales are $U_c=a\epsilon^+E_0^2/\mu^+$ and $\tau_{EHD}=a/U_c=\mu^+/(\epsilon^+E_0^2)$. We scale electric potential with $aE_0$, surface charge with $\epsilon^+E_0$, and surface stress with $a\epsilon^+E_0^2$. The dimensionless material ratios and forcing parameters are
\begin{equation}
\begin{aligned}
    &R= \frac{\sigma^+}{\sigma^-}, \quad
    Q = \frac{\epsilon^-}{\epsilon^+}, \quad
    \lambda = \frac{\mu^-}{\mu^+},  \quad
    Re_E = \frac{\epsilon^{+2}E_0^2}{\sigma^+\mu^+}, \\[3pt]
    &\CaE = \frac{a\epsilon^+E_0^2}{\gamma}, \quad
    \Bqm = \frac{\mu_s}{\mu^+a}, \quad
    \Bqk = \frac{\kappa_s}{\mu^+a}.
\end{aligned}
\label{eq:DimensionlessParameters}
\end{equation}
Here $R$ is the exterior-to-interior conductivity ratio, $Q$ the interior-to-exterior permittivity ratio, and $\lambda$ the interior-to-exterior viscosity ratio. The product $RQ=(\epsilon^-/\sigma^-)/(\epsilon^+/\sigma^+)$ is the ratio of interior to exterior charge-relaxation times. The electric capillary number $\CaE$ measures electric relative to capillary stress. The Boussinesq numbers $\Bqm$ and $\Bqk$ measure surface shear and dilatational viscous stresses relative to bulk viscous stress. The electric Reynolds number $Re_E$ compares the exterior charge-relaxation time $\epsilon^+/\sigma^+$ with the electrohydrodynamic flow time $\tau_{EHD}$. At fixed material properties, $\CaE$ and $Re_E$ both increase with $E_0^2$, whereas the Boussinesq numbers increase as the drop radius decreases.

\subsection{Dimensionless governing equations}
\label{Sec:Formulation_Dimensionless}

In the remainder of the paper, the same symbols denote dimensionless fields and geometric quantities. In these variables, Laplace's equation \eqref{eq:DimensionalElectricPotential} and the continuity of the potential keep their form, and the far-field condition becomes $\varphi^++r\cos\theta\to0$ as $r\to\infty$. In dimensionless form, the charge balance \eqref{eq:DimensionalChargeBalance} becomes
\begin{equation}
    Re_E\left(\frac{\mathrm{D}q}{\mathrm{D}t}
    +q\,\bnabla_s\cdot\vel\right)
    +E_n^+-\frac{1}{R}E_n^-=0.
    \label{eq:DimensionlessChargeBalance}
\end{equation}
Charge accumulation and convection are multiplied by $Re_E$ and therefore vanish in the limit $Re_E\to0$ considered here. The conduction condition \eqref{eq:DimensionalConduction} then becomes
\begin{equation}
    E_n^-=R\,E_n^+\qquad\text{on }S,
    \label{eq:ConductionBalance}
\end{equation}
and the surface charge \eqref{eq:SurfaceCharge} becomes $q=E_n^+-QE_n^-=(1-RQ)E_n^+$. Thus the electric field and surface charge are determined by the instantaneous geometry. Because $Re_E$ grows with $E_0^2$, the neglect of charge accumulation and convection becomes less well justified as the imposed field increases. For a silicone-oil drop of radius 2\,mm in castor oil, for example, $Re_E\approx2.5\,\CaE$ \citep{Lanauze2015}. At steady state, the neglected terms describe the convection of surface charge by the interfacial flow. Surface viscosity slows this flow \citep{Nganguia2023}, so the approximation is better justified for viscous interfaces than for clean ones. For a nearly spherical drop, the sign of $1-RQ$ determines the direction of the interfacial circulation, the Taylor circulation: equator to poles for $RQ<1$, and poles to equator for $RQ>1$ \citep{Taylor1966, LacHomsy2007}.

Using the conduction condition \eqref{eq:ConductionBalance} and the material ratios, the dimensionless Maxwell traction jump \eqref{eq:MaxwellTraction} becomes
\begin{equation}
    \jump{\f^E}=q\,\mathbf{E}_t
    +\frac12\left[(1-QR^2)(E_n^+)^2-(1-Q)|\mathbf{E}_t|^2\right]\unitNormal.
    \label{eq:DimensionlessMaxwellTraction}
\end{equation}
The dimensionless Stokes equations are
\begin{equation}
    -\bnabla p^++\nabla^2\vel^+=\mathbf{0},\qquad
    -\bnabla p^-+\lambda\nabla^2\vel^-=\mathbf{0},\qquad
    \bnabla\cdot\vel^\pm=0.
    \label{eq:DimensionlessStokes}
\end{equation}
The dimensionless traction balance is
\begin{equation}
    \jump{\f^H}+\jump{\f^E}
    =\frac{2H}{\CaE}\,\unitNormal
    -2\Bqm\,\bnabla_s\cdot\mathbf{D}_s^d
    -\Bqk\,\bnabla_s\cdot\big[(\bnabla_s\cdot\vel)\mathbf{P}\big].
    \label{eq:DimensionlessTractionBalance}
\end{equation}
These dimensionless equations, together with the kinematic conditions \eqref{eq:DimensionalKinematics}, form the free-boundary problem solved below by the spectral boundary integral method.

\section{Numerical method}
\label{Sec:Method}

\subsection{Boundary integral formulation}
\label{Sec:Method_BIE}

Because the electric and Stokes problems are linear in the bulk, the coupled free-boundary problem can be written as boundary integral equations on the instantaneous drop surface \citep{Pozrikidis1992, Sherwood1988, LacHomsy2007}. All equations in this section are written in dimensionless form using the scaling of Sec.~\ref{Sec:Formulation_Parameters}. We write $\rbold=\chibold-\xibold$ for the vector from an integration point $\xibold\in S$ to a target point $\chibold\in S$, with $\hat{\rbold}=\rbold/|\rbold|$. In this dimensionless formulation the imposed field is $\mathbf{e}_z$.

For the electric problem, the conditions of Sec.~\ref{Sec:Formulation_Electric} lead to a single-layer representation, where the disturbance of the applied potential is generated by a distribution of sources on $S$ with density $\jump{E_n}$. With the conduction condition \eqref{eq:ConductionBalance}, this density is $(1-R)E_n^+$, and the interfacial electric problem reduces to a Fredholm equation of the second kind for the exterior normal field $E_n^+$ \citep{BaygentsRivetteStone1998, LacHomsy2007},
\begin{equation}
	\frac{1+R}{2}\,E_n^+(\chibold)
	- \frac{1-R}{4\pi}\int_S \frac{\hat{\rbold}\cdot\unitNormal(\chibold)}{|\rbold|^2}\,E_n^+(\xibold)\,\dS
	= \unitNormal(\chibold)\cdot\mathbf{e}_z ,
	\qquad \chibold \in S .
	\label{eq:ElectricBIE}
\end{equation}
After solving \eqref{eq:ElectricBIE}, the surface charge follows as $q=(1-RQ)E_n^+$ (Sec.~\ref{Sec:Formulation_Dimensionless}). The tangential field, which is continuous across $S$, is recovered from the same representation through the average $\bar{\mathbf{E}}=(\mathbf{E}^++\mathbf{E}^-)/2$ of the fields on the two sides,
\begin{equation}
	\mathbf{E}_t(\chibold) = \bar{\mathbf{E}}(\chibold) - \frac{1+R}{2}\,E_n^+(\chibold)\,\unitNormal(\chibold),
	\qquad
	\bar{\mathbf{E}}(\chibold) = \mathbf{e}_z + \frac{1-R}{4\pi}\int_S^{\mathscr{PV}} \frac{\hat{\rbold}}{|\rbold|^2}\,E_n^+(\xibold)\,\dS ,
	\label{eq:TangentialField}
\end{equation}
which together determine the dimensionless Maxwell traction \eqref{eq:DimensionlessMaxwellTraction} on the current geometry.

The hydrodynamic problem is written using the standard boundary integral equation for two-phase Stokes flow \citep{Pozrikidis1992, Rahimian2015},
\begin{equation}
	\vel(\chibold)
	+ \frac{\lambda - 1}{8\pi}\int_S \Kbold(\chibold, \xibold)\cdot\left[\vel(\xibold) - \vel(\chibold)\right]\dS
	= - \frac{1}{8\pi}\int_S \Gbold(\chibold, \xibold)\cdot\jump{\f^H(\xibold)}\,\dS ,
	\qquad \chibold \in S ,
	\label{eq:StokesBIE}
\end{equation}
with Stokeslet and stresslet kernels
\begin{equation}
	\Gbold(\chibold, \xibold) = \frac{1}{|\rbold|}\left(\mathbf{I} + \hat{\rbold}\hat{\rbold}\right),
	\qquad
	\Kbold(\chibold, \xibold) = \frac{6}{|\rbold|^2}\left[\hat{\rbold}\cdot\unitNormal(\xibold)\right]\hat{\rbold}\hat{\rbold} .
	\label{eq:StokesKernels}
\end{equation}
The double-layer term, the integral with $\Kbold$, accounts for the viscosity contrast and vanishes at $\lambda=1$. The subtraction of $\vel(\chibold)$ in it uses the identity $\int_S\Kbold(\chibold,\xibold)\,\dS=-4\pi\mathbf{I}$ for $\chibold\in S$ \citep{Pozrikidis1992}, which makes the integrand bounded and the coefficient of $\vel(\chibold)$ equal to 1. The hydrodynamic traction jump $\jump{\f^H}$ in \eqref{eq:StokesBIE} is given by the traction balance \eqref{eq:DimensionlessTractionBalance}. The capillary and electric terms in \eqref{eq:DimensionlessTractionBalance} are known once the geometry and the electric field have been updated. The surface-viscous terms instead are linear in the unknown interfacial velocity. We therefore substitute them into \eqref{eq:StokesBIE}, move them to the left-hand side, and solve for the velocity implicitly, together with the double-layer term \citep{Chao2021, Gounley2016}.
This keeps the computations stable at large Boussinesq numbers.
In the clean, viscosity-matched limit ($\lambda=1$, $\Bqk=\Bqm=0$), Eq.~\eqref{eq:StokesBIE} gives the interfacial velocity directly by quadrature, without solving a linear system.

\subsection{Spectral discretization and time integration}
\label{Sec:Method_Discretization}

The drop surface is represented as a smooth mapping of the unit sphere, parameterized by the colatitude $\vartheta\in[0,\pi]$ and longitude $\psi\in[0,2\pi)$. These parameters differ from the physical polar angle $\theta$ of Sec.~\ref{Sec:Formulation} once the drop deforms and the surface grid is reparameterized. The position vector of the surface is expanded in real spherical harmonics through degree $N$,
\begin{equation}
	\xibold(\vartheta, \psi) = \sum_{n=0}^{N} \left[ \frac{\mathbf{a}_{0n}^{\xibold}}{2}\mathcal{P}_n^0(\cos{\vartheta})
	+ \sum_{m=1}^n \mathcal{P}_n^m(\cos{\vartheta})
	\left(\mathbf{a}_{mn}^{\xibold} \cos{m\psi} - \mathbf{b}_{mn}^{\xibold} \sin{m\psi}\right) \right].
	\label{eq:SphericalHarmonicsExpansion}
\end{equation}
Here $\mathcal{P}_n^m$ are the associated Legendre functions, normalized as in SPHEREPACK \citep{Adams1999}, and $\mathbf{a}_{mn}^{\xibold}$ and $\mathbf{b}_{mn}^{\xibold}$ are the vector-valued expansion coefficients of the position.
The interfacial velocity, the traction jump and the normal electric field are expanded on the same basis and collocated on a tensor grid of $(N+1)\times2(N+1)$ points, Gauss--Legendre in $\vartheta$ and uniform in $\psi$. Spherical-harmonic transforms are computed with the SPHEREPACK library \citep{Adams1999, Swarztrauber2000}. The surface geometry and the differential operators in \eqref{eq:DimensionlessTractionBalance} are evaluated by spectral differentiation, which avoids an additional finite-difference error in the surface-viscous stresses.

The kernels of \eqref{eq:ElectricBIE} and of the double-layer term in \eqref{eq:StokesBIE} contain the factor $\hat{\rbold}\cdot\unitNormal=O(|\rbold|)$ for nearby points on a smooth surface. Like the Stokeslet, they are therefore weakly singular, of $1/|\rbold|$ type. The kernel $\hat{\rbold}/|\rbold|^2$ in \eqref{eq:TangentialField} has no such factor, and that integral exists as a principal value. All these integrals are computed with a rotation-based quadrature. For each target point $\chibold$, the coordinate system is rotated to place the pole at $\chibold$, the integrand is evaluated on a finer grid, and the $1/|\rbold|$ singularity is treated analytically through precomputed weights built on the Legendre generating function \citep{Graham2002, Ganesh2004, Veerapaneni2011b}. Products of fields are evaluated on finer grids and filtered once per step to avoid aliasing errors.

The discrete equations are solved in a Galerkin formulation \citep{Ganesh2004, Rahimian2015} with the generalized minimal residual method (GMRES) \citep{SaadSchultz1986}. The boundary integral operator is applied in matrix-free form: the integrals are evaluated directly at each iteration, without assembling a matrix. The solution of the previous time step serves as the initial guess. For surface-viscous interfaces, only a preconditioner, an approximation of the operator that speeds up the convergence of GMRES, is assembled as a matrix and factorized on the current geometry. Related spectral boundary integral formulations are described by \citet{Zhao2010}, \citet{Veerapaneni2011b}, \citet{SorgentoneTornberg2018}, \citet{SorgentoneVlahovska2019}, \citet{Firouznia2022}, and in Refs.~\cite{Gurbuz2021thesis, Gurbuz2023, Gurbuz2026compound}.

The interface is advanced through the kinematic condition \eqref{eq:DimensionalKinematics}, $\partial\xibold/\partial t\cdot\unitNormal=\vel\cdot\unitNormal$, using an adaptive embedded Runge--Kutta pair with error-based step-size control \citep{BogackiShampine1989, HairerNorsettWanner1993}. The time step is reduced during rapid transients and increased as the drop approaches a steady state. Since the normal velocity determines the shape evolution but not the tangential parameterization, an energy-minimizing reparameterization \citep{SorgentoneTornberg2018, Sorgentone2025} is applied when needed to maintain the quality of the surface grid and the rapid decay of the spherical-harmonic coefficients. The enclosed volume is restored after each step by rescaling the drop uniformly about its centroid. A steady state is considered to be reached when the
maximum dimensionless normal interfacial velocity
falls below $10^{-4}$.
The finite-deformation calculations reported here use $N=15$, while the small-deformation benchmark of Sec.~\ref{Sec:Results_Validation} uses $N=8$.

The clean-interface ($Bq_\mu = Bq_\kappa =0$) implementation has been checked against the small-deformation theories of \citet{Taylor1966} and \citet{Ajayi1978}, and against the axisymmetric finite-deformation calculations of \citet{LacHomsy2007} on both the prolate and the oblate branches. The agreement with Taylor's theory at small $\CaE$ is visible in Figs.~\ref{fig:dropDispVsCaE_ProlateA}, \ref{fig:dropDispVsCaE_ProlateB} and \ref{fig:dropDispVsCaE_Oblate}.
With surface viscosity active, the quantitative comparison with \citet{MandalChakraborty2017} is presented in Sec.~\ref{Sec:Results_Validation}. During every run, the drift of the drop volume before each correction and the net hydrodynamic force on the drop, which should vanish, are monitored and remain at levels consistent with the discretization error.

\section{Results and discussion}
\label{Sec:Results}

In this section, we present results obtained using parameter values from previous studies \cite{MandalChakraborty2017,LacHomsy2007} to validate our numerical simulations and facilitate direct comparisons with established results. These parameter choices also represent distinct electrohydrodynamic regimes, encompassing both prolate and oblate drop deformations with different directions of interfacial flow. We first benchmark our numerical results against the small-deformation theory of Mandal and Chakraborty \cite{MandalChakraborty2017} (Sec.~IV A). We then examine in detail three representative cases previously investigated by Lac and Homsy \cite{LacHomsy2007} for clean drops undergoing finite deformations, each corresponding to a distinct electrohydrodynamic regime, to elucidate the individual and combined effects of surface shear and dilatational viscosities on drop deformation (Secs.~IV B--D).

\subsection{Benchmark against small-deformation theory}
\label{Sec:Results_Validation}

We characterize the drop shape using the Taylor deformation parameter,
\begin{equation}
    D=\frac{l_\parallel-l_\perp}{l_\parallel+l_\perp},
    \label{eq:DeformationParameter}
\end{equation}
where $l_\parallel$ and $l_\perp$ are the drop dimensions parallel and perpendicular to the applied field. A prolate drop has $D>0$, while an oblate drop has $D<0$. Mandal and Chakraborty \cite{MandalChakraborty2017} extended Taylor's classical small-deformation theory \cite{Taylor1966} to account for surface viscosities. Expressed in our notation, their leading-order prediction for the drop deformation is
\begin{align}
D=\frac{9 F_d}{16(1+2R)^2}Ca_E+O(Ca_E^2),
\end{align}
where
\begin{align}
F_d =& \ (1-R)^2+2R(1-RQ)+
    \frac{3(2+3\lambda)R(1-RQ)}{5(1+\lambda)} \notag \\
&+\frac{6R(1-RQ)\left[Bq_\kappa(4+\lambda)-Bq_\mu(4+6\lambda)\right]}
{5(1+\lambda)\left[5(1+\lambda)+6Bq_\kappa+4Bq_\mu\right]} \label{eqn:TD}
\end{align}
is the modified Taylor discriminating function, with the final term accounting for the effects of surface shear and dilatational viscosities. In the clean-interface limit ($Bq_\mu=Bq_\kappa=0$), this term vanishes, recovering Taylor's classical result \cite{Taylor1966}.

\begin{figure}
	\centering
	\includegraphics[width=0.5\linewidth]{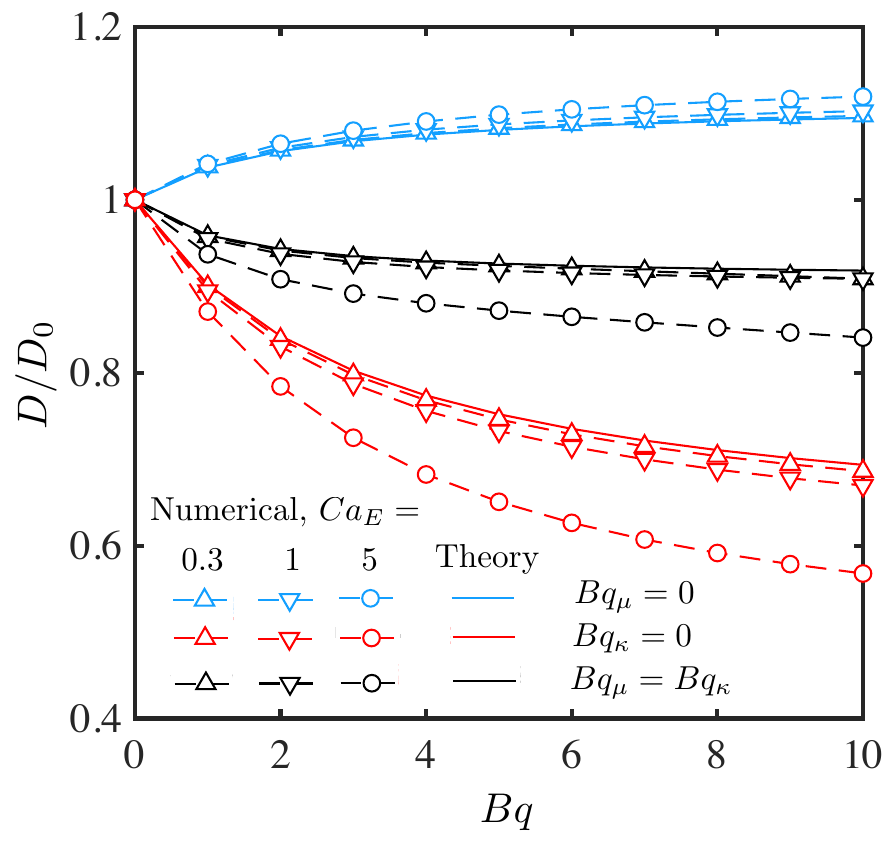}
	\caption{Normalized steady-state deformation $D/D_0$ as a function of the Boussinesq number $Bq$ for
$(R,Q,\lambda)=(0.8,1.0566,1.4706)$, where $D_0$ is the
deformation of a clean drop at the same electric capillary
number. The individual and combined effects of surface
viscosities are illustrated for pure surface dilatational
viscosity ($Bq_\mu=0$, $Bq_\kappa=Bq$; blue), pure surface
shear viscosity ($Bq_\mu=Bq$, $Bq_\kappa=0$; red), and
the presence of both surface viscosities
($Bq_\mu=Bq_\kappa=Bq$; black).
Symbols connected by broken lines represent numerical
results at $Ca_E=0.3$, $1$, and $5$, while solid lines
represent the small-deformation predictions of
Mandal and Chakraborty~\cite{MandalChakraborty2017}.
}
	\label{fig:Validation_MandalChakraborty}
\end{figure}

Using the same parameter values as those considered by Mandal and Chakraborty \cite{MandalChakraborty2017}, Fig.~\ref{fig:Validation_MandalChakraborty} presents the predictions of their small-deformation theory (solid lines) for the individual and combined effects of surface shear and dilatational viscosities on drop deformation. The deformation is normalized by its clean-interface value, $D_0 = D(Bq_\mu = Bq_\kappa=0)$, at the same electric capillary number, allowing the effects of surface viscosities to be isolated. At small electric capillary numbers (e.g. $Ca_E=0.3$, upward triangles), the numerical results agree well with the theoretical predictions over the entire range of Boussinesq numbers considered, validating our numerical implementation of the Boussinesq--Scriven interfacial stress model. The results reveal that surface shear and dilatational viscosities, individually, have opposing effects on drop deformation: increasing surface shear viscosity suppresses deformation ($D/D_0 <1$), whereas increasing surface dilatational viscosity enhances it ($D/D_0>1$). When both viscosities are present with $Bq_\mu = Bq_\kappa$, their combined effects result in a relatively modest net suppression of deformation. As the electric capillary number increases, the numerical simulations capture finite deformation effects beyond the small deformation theory, revealing a stronger suppression of drop deformation by surface shear viscosity as well as a stronger enhancement by surface dilatational viscosity than predicted by the theory. Specifically, at $Ca_E=5$, surface shear viscosity reduces the deformation parameter by more than 40\% at $Bq_\mu=10$ (red circles), whereas surface dilatational viscosity increases it by approximately 12\% at $Bq_\kappa=10$ (blue circles), both relative to the corresponding clean interface case. When both surface viscosities are present at $Bq_\mu=Bq_\kappa=10$, their competing effects result in a net reduction of approximately 16\% in the deformation parameter (black circles). While the small-deformation theory qualitatively predicts these trends, the substantial quantitative differences between its predictions and our numerical results at higher electric capillary numbers highlight the importance of numerical simulations in accurately capturing the effects of surface viscosities in these regimes.

\subsection{Prolate drops with equator-to-pole circulation}
\label{Sec:Results_ProlateA}

In this and the following two subsections (Secs.~IV B--IV D), we revisit three representative cases previously examined by \citet{LacHomsy2007} for clean drops undergoing large deformations approaching breakup in different electrohydrodynamic regimes. We first consider the prolate regime with equator-to-pole interfacial circulation (type $\mathrm{PR}_\text{A}$), characterized by $(R,Q,\lambda)=(0.1,0.1,1)$. For this parameter set, $RQ<1$, and the tangential electric stress drives interfacial flow from the equator toward the poles. The resulting electrohydrodynamic circulation reinforces the prolate deformation induced by the normal electric stresses.

Fig.~3 presents the steady-state deformation parameter $D$ as a function of the electric capillary number $Ca_E$ for a clean drop and drops with surface shear viscosity alone ($Bq_\mu=10$), surface dilatational viscosity alone ($Bq_\kappa=10$), and both viscosities present ($Bq_\mu=Bq_\kappa=10$). For the clean-interface case, our numerical results agree well with those of \citet{LacHomsy2007}. At small electric capillary numbers, the numerical results also follow the corresponding small-deformation predictions of Taylor \cite{Taylor1966} and \citet{MandalChakraborty2017}, confirming the expected leading-order behavior. As $Ca_E$ increases, the deformation becomes increasingly nonlinear, and the numerical results depart substantially from the small-deformation predictions.

The results reveal that surface shear and dilatational viscosities have opposing effects on the steady-state deformation of a prolate drop of type $\mathrm{PR}_\text{A}$. Surface shear viscosity suppresses drop deformation, whereas surface dilatational viscosity enhances it. These effects become increasingly pronounced at larger electric capillary numbers. Specifically, at $Ca_E=0.32$, the clean drop reaches a deformation parameter of approximately $D=0.30$. Introducing surface shear viscosity alone reduces the deformation to approximately $D=0.20$, corresponding to a reduction of about one-third relative to the clean-interface case. In contrast, surface dilatational viscosity alone increases the deformation to approximately $D=0.40$, representing an enhancement of about one-third. When both surface viscosities are present at $Bq_\mu=Bq_\kappa=10$, their competing effects result in a modest net suppression of deformation relative to the clean-interface case, indicating that the suppressive effect of surface shear viscosity dominates over the enhancing effect of surface dilatational viscosity. The spheroidal model of \citet{Nganguia2023} predicts the same trends, including the net suppression at equal Boussinesq numbers.

\begin{figure}
	\centering
	\includegraphics[width=0.5\linewidth]{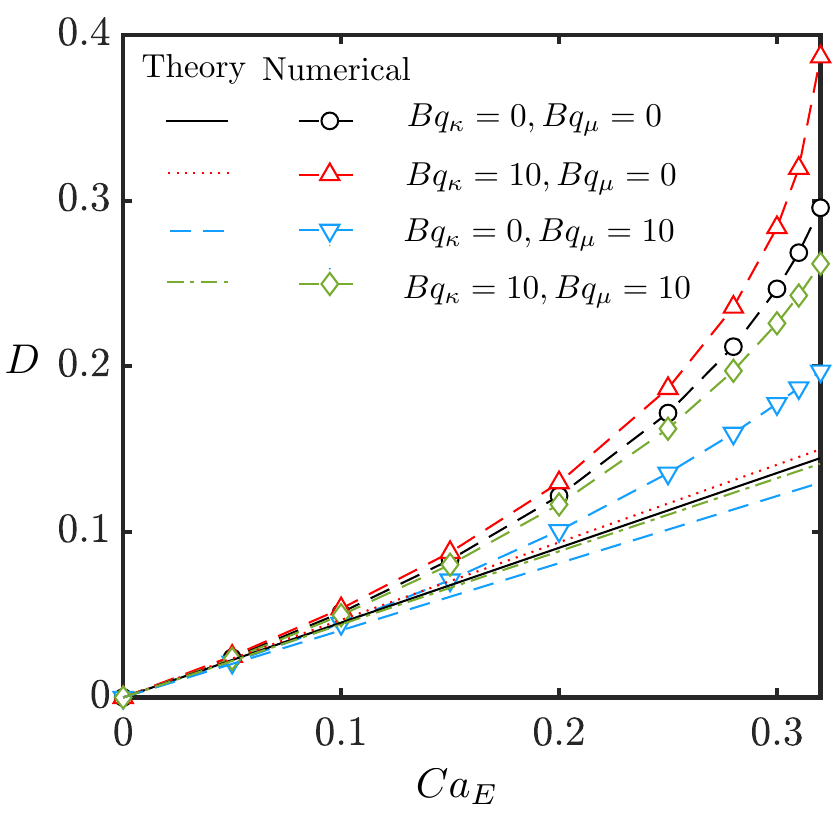}
	\caption{Steady-state deformation parameter $D$ as a function
of the electric capillary number $Ca_E$ for a prolate
drop with equator-to-pole circulation (type $\mathrm{PR}_A$),
characterized by $(R,Q,\lambda)=(0.1,0.1,1)$.
The individual and combined effects of surface viscosities
are illustrated for a clean interface
($Bq_\kappa=Bq_\mu=0$; black), pure surface dilatational
viscosity ($Bq_\kappa=10$, $Bq_\mu=0$; red),
pure surface shear viscosity
($Bq_\kappa=0$, $Bq_\mu=10$; blue), and the presence
of both surface viscosities ($Bq_\kappa=Bq_\mu=10$; green).
Lines without symbols represent the small-deformation
predictions of Taylor~\cite{Taylor1966} and
Mandal and Chakraborty~\cite{MandalChakraborty2017}, while symbols
represent numerical results.
}
	\label{fig:dropDispVsCaE_ProlateA}
\end{figure}

\begin{figure}
	\centering
	\includegraphics[width=\linewidth]{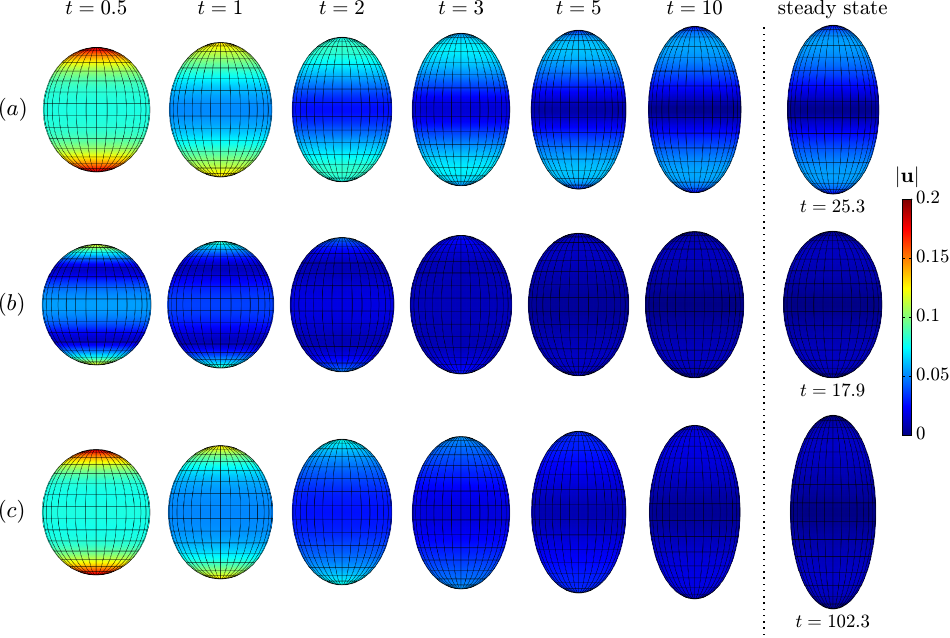}
	\caption{Transient deformation of a prolate drop with
equator-to-pole circulation (type $\mathrm{PR}_A$)
at $(R,Q,\lambda)=(0.1,0.1,1)$ and $Ca_E=0.32$.
The effects of surface viscosities on the deformation
dynamics are illustrated for (a) a clean drop
($Bq_\kappa=Bq_\mu=0$), (b) a drop with pure surface
shear viscosity ($Bq_\kappa=0$, $Bq_\mu=10$), and
(c) a drop with pure surface dilatational viscosity
($Bq_\kappa=10$, $Bq_\mu=0$).
The applied electric field is vertical, and the color
indicates the magnitude of the interfacial velocity
$|\mathbf{u}|$. The rightmost column displays the
steady-state shapes and the corresponding times
at which steady state is reached.}
	\label{fig:Snapshots_ProlateA}
\end{figure}

To further illustrate the influence of surface viscosities on the deformation dynamics, Fig.~4 displays the transient evolution of three drops considered in Fig.~3: (a) a clean drop, (b) a drop with surface shear viscosity alone, and (c) a drop with surface dilatational viscosity alone, all at $Ca_E=0.32$. Starting from an initially spherical shape, the drops elongate along the applied electric field with different transient responses and approach different steady-state shapes.
The clean drop reaches its steady-state shape at approximately $t=25$, while the drop with surface shear viscosity reaches a less deformed steady state earlier, at approximately $t=18$.  In contrast, the drop with surface dilatational viscosity exhibits the largest deformation and the steady-state criterion is not satisfied until approximately $t=102$. These results demonstrate how surface shear and dilatational viscosities affect not only the magnitude of steady-state drop deformation but also the transient evolution and the time required to reach steady state.

\subsection{Prolate drops with pole-to-equator circulation}
\label{Sec:Results_ProlateB}

\begin{figure}
	\centering
	\includegraphics[width=0.5\linewidth]{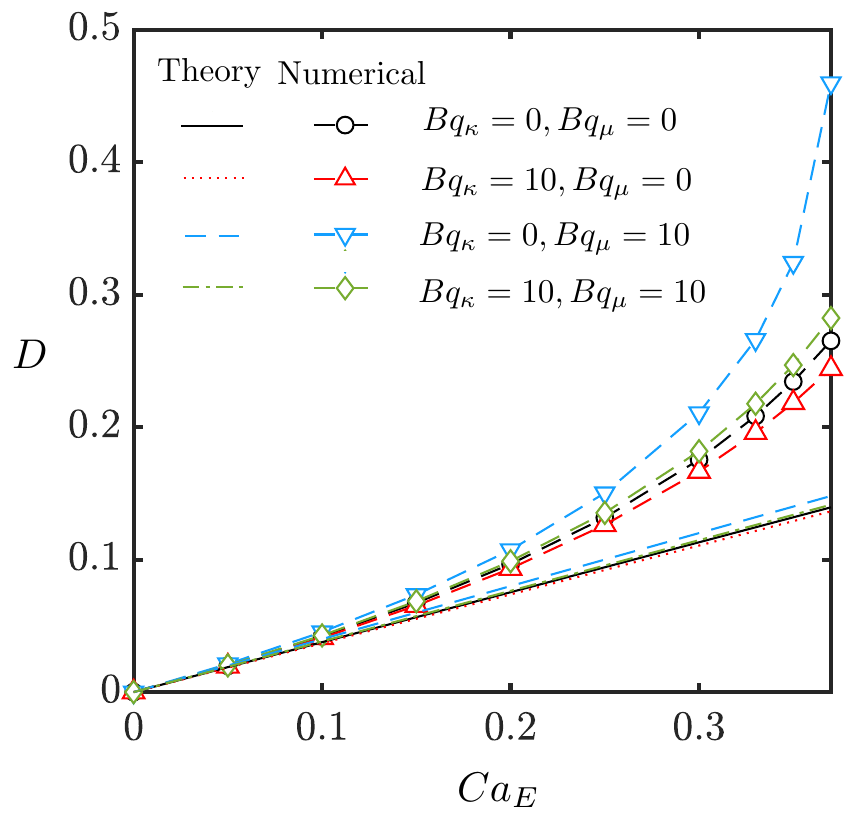}
	\caption{Steady-state deformation parameter $D$ as a function
of the electric capillary number $Ca_E$ for a prolate
drop with pole-to-equator circulation (type $\mathrm{PR}_B$),
characterized by $(R,Q,\lambda)=(0.04,50,1)$.
The individual and combined effects of surface viscosities
are illustrated for a clean interface
($Bq_\kappa=Bq_\mu=0$; black), pure surface dilatational
viscosity ($Bq_\kappa=10$, $Bq_\mu=0$; red),
pure surface shear viscosity
($Bq_\kappa=0$, $Bq_\mu=10$; blue), and the presence
of both surface viscosities ($Bq_\kappa=Bq_\mu=10$; green).
Lines without symbols represent the small-deformation
predictions of Taylor~\cite{Taylor1966} and
Mandal and Chakraborty~\cite{MandalChakraborty2017}, while symbols
represent numerical results.}
	\label{fig:dropDispVsCaE_ProlateB}
\end{figure}

We next consider a prolate drop with pole-to-equator interfacial circulation (type $\mathrm{PR}_\text{B}$), characterized by $(R,Q,\lambda)=(0.04,50,1)$. For this parameter set, $RQ=2>1$, and the tangential electric stress drives interfacial flow from the poles toward the equator, opposite to the circulation direction in the previous case. Although the normal electric stresses favor prolate deformation, the electrohydrodynamic circulation opposes this elongation. This case therefore allows us to examine how the effects of surface viscosities change when the direction of interfacial circulation is reversed. Fig.~\ref{fig:dropDispVsCaE_ProlateB} presents the steady-state deformation parameter $D$ as a function of the electric capillary number $Ca_E$ for the clean drop and drops with surface shear viscosity alone ($Bq_\mu=10$), surface dilatational viscosity alone ($Bq_\kappa=10$), and both viscosities present ($Bq_\mu=Bq_\kappa=10$). For the clean-interface case, our numerical results agree well with those of Lac and Homsy~\cite{LacHomsy2007}. At small electric capillary numbers, the numerical results also follow the corresponding small-deformation predictions of Taylor \cite{Taylor1966} and \citet{MandalChakraborty2017}. As $Ca_E$ increases, the deformation becomes increasingly nonlinear, with substantial deviations from the small-deformation predictions, as observed in the previous case.

\begin{figure}
	\centering
	\includegraphics[width=\linewidth]{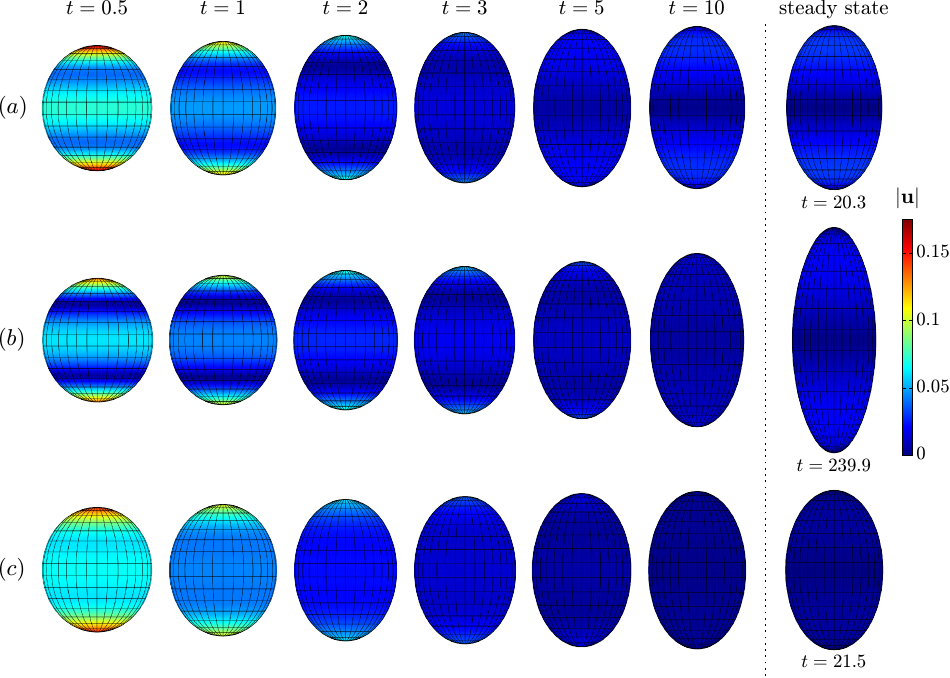}
	\caption{Transient deformation of a prolate drop with
pole-to-equator circulation (type $\mathrm{PR}_B$)
at $(R,Q,\lambda)=(0.04,50,1)$ and $Ca_E=0.37$.
The effects of surface viscosities on the deformation
dynamics are illustrated for (a) a clean drop
($Bq_\kappa=Bq_\mu=0$), (b) a drop with pure surface
shear viscosity ($Bq_\kappa=0$, $Bq_\mu=10$), and
(c) a drop with pure surface dilatational viscosity
($Bq_\kappa=10$, $Bq_\mu=0$).
The applied electric field is vertical, and the color
indicates the magnitude of the interfacial velocity
$|\mathbf{u}|$. The rightmost column displays the
steady-state shapes and the corresponding times
at which steady state is reached.}
	\label{fig:Snapshots_ProlateB}
\end{figure}

In contrast to results in Sec.~\ref{Sec:Results_ProlateA}, the effects of surface shear and dilatational viscosities on steady-state deformation are reversed compared with those observed for the prolate drop of type $\mathrm{PR}_\text{A}$. Surface shear viscosity now enhances drop deformation, whereas surface dilatational viscosity suppresses it. These contrasting effects become more pronounced at larger electric capillary numbers, particularly for surface shear viscosity. Specifically, at $Ca_E=0.37$, the clean drop reaches a deformation parameter of approximately $D=0.26$. Introducing surface shear viscosity alone increases the deformation to approximately $D=0.46$, corresponding to an enhancement of about 75\% relative to the clean-interface case. In contrast, surface dilatational viscosity alone slightly reduces the deformation to approximately $D=0.24$. When both surface viscosities are present at $Bq_\mu=Bq_\kappa=10$, their competing effects result in a modest net enhancement of deformation to approximately $D=0.28$, indicating that the effect of surface shear viscosity dominates over that of surface dilatational viscosity, as also observed for the type $\mathrm{PR}_\text{A}$ drop. \citet{Nganguia2023} found the same reversal, including the net enhancement at equal Boussinesq numbers.

Figure~6 presents the transient deformation of the type $\mathrm{PR}_B$ drop, revealing a different response to surface shear viscosity compared with the type $\mathrm{PR}_A$ drop examined in Fig.~\ref{fig:Snapshots_ProlateA}. At $Ca_E=0.37$, the clean drop and the drop with surface dilatational viscosity alone reach their steady-state shapes at approximately $t=20$ and $t=21$, respectively, with the latter exhibiting a modest reduction in deformation from $D\approx0.26$ to $D\approx0.24$. In contrast, the drop with surface shear viscosity alone requires considerably more time to reach steady state. Its deformation increases from approximately $D=0.30$ at $t=10$ to $D=0.46$, reaching steady state only at approximately $t=240$. Thus, the enhanced deformation due to surface shear viscosity in the type $\mathrm{PR}_B$ drop is associated with a longer time to reach steady state, whereas the suppressed deformation in the type $\mathrm{PR}_A$ drop is associated with a shorter time to reach steady state.

\subsection{Oblate drops}
\label{Sec:Results_Oblate}

We finally consider an oblate drop characterized by
$(R,Q,\lambda)=(10,2,1)$. As in the case of the prolate drop
of type $\mathrm{PR}_\text{B}$, the tangential electric stress drives
interfacial flow from the poles toward the equator ($RQ>1$).
However, for this parameter set, the normal electric stresses
favor oblate deformation, and the electrohydrodynamic
circulation reinforces rather than opposes the deformation.
This case therefore allows us to examine whether the effects
of surface viscosities on drop deformation depend on the
direction of interfacial circulation or on its role in
promoting or opposing the deformation.

\begin{figure}
	\centering
	\includegraphics[width=0.5\linewidth]{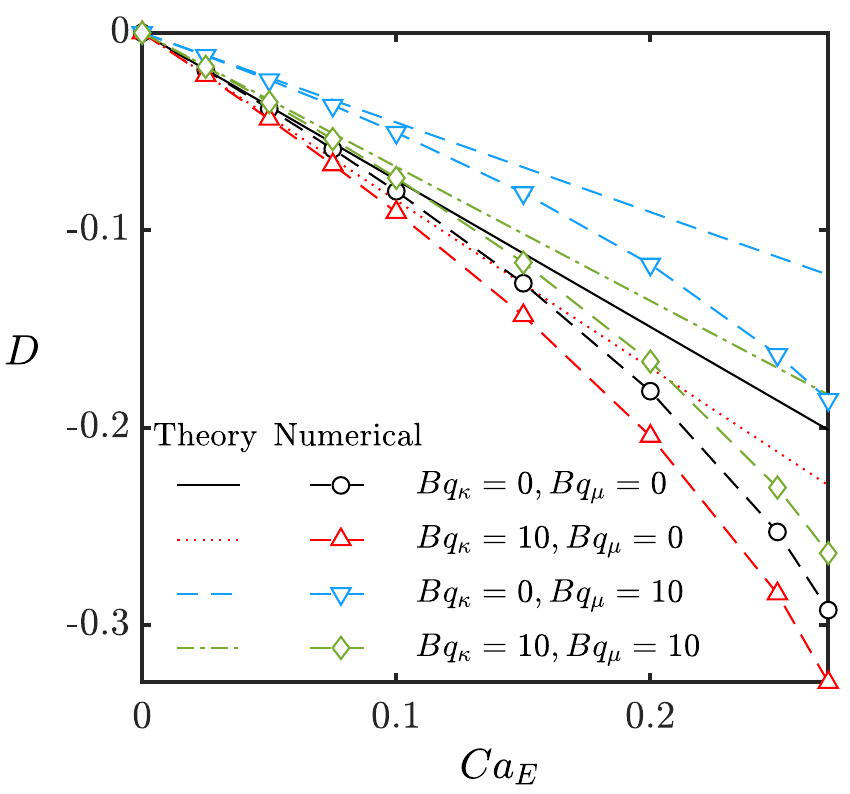}
	\caption{Steady-state deformation parameter $D$ as a function
of the electric capillary number $Ca_E$ for an oblate
drop with pole-to-equator circulation, characterized by
$(R,Q,\lambda)=(10,2,1)$.
The individual and combined effects of surface viscosities
are illustrated for a clean interface
($Bq_\kappa=Bq_\mu=0$; black), pure surface dilatational
viscosity ($Bq_\kappa=10$, $Bq_\mu=0$; red),
pure surface shear viscosity
($Bq_\kappa=0$, $Bq_\mu=10$; blue), and the presence
of both surface viscosities ($Bq_\kappa=Bq_\mu=10$; green).
Lines without symbols represent the small-deformation
predictions of Taylor~\cite{Taylor1966} and
Mandal and Chakraborty~\cite{MandalChakraborty2017}, while symbols
represent numerical results.}
	\label{fig:dropDispVsCaE_Oblate}
\end{figure}

Figure~\ref{fig:dropDispVsCaE_Oblate} presents the deformation parameter $D$ as a function
of the electric capillary number $Ca_E$ for the same combinations
of surface viscosities considered in the preceding two cases. The numerical results for the clean drop agree well with those
of Lac and Homsy~\cite{LacHomsy2007}. As in the two prolate
cases, the numerical results follow the corresponding
small-deformation predictions at small electric capillary
numbers but exhibit increasingly nonlinear deformation
responses as $Ca_E$ increases. Despite having the same direction of interfacial circulation
as the type $\mathrm{PR}_\text{B}$ drop, the oblate drop exhibits
qualitatively opposite responses to surface viscosities:
surface shear viscosity suppresses the magnitude of deformation,
whereas surface dilatational viscosity enhances it. Specifically,
at $Ca_E=0.27$, the clean drop exhibits a deformation parameter
of approximately $D=-0.29$. Introducing surface shear viscosity
alone ($Bq_\mu=10$) reduces the magnitude of deformation to
approximately $D=-0.19$, corresponding to a reduction of about 36\% relative to the clean-interface case. In contrast,
surface dilatational viscosity alone ($Bq_\kappa=10$) produces
a more flattened drop, with $D\approx-0.33$. When both surface
viscosities are present at $Bq_\mu=Bq_\kappa=10$, their competing
effects result in a net suppression of oblate deformation,
consistent with the more pronounced influence of surface shear
viscosity observed in the two prolate cases.

The comparison among the three electrohydrodynamic regimes
reveals an interesting distinction. Although the oblate drop
and the prolate drop of type $\mathrm{PR}_A$ exhibit opposite
directions of interfacial circulation, the effects of surface
viscosities on the magnitude of deformation are qualitatively
similar. In both cases, the electrohydrodynamic circulation
reinforces the deformation induced by the normal electric
stresses. In contrast, when the circulation opposes the
deformation, as in the type $\mathrm{PR}_B$ drop, the roles
of the two surface viscosities are reversed. These observations
suggest that the effects of surface viscosities on drop
deformation are intimately related to the role of the
electrohydrodynamic circulation in the deformation process,
rather than simply to the direction of the interfacial flow.

\begin{figure}
	\centering
	\includegraphics[width=\linewidth]{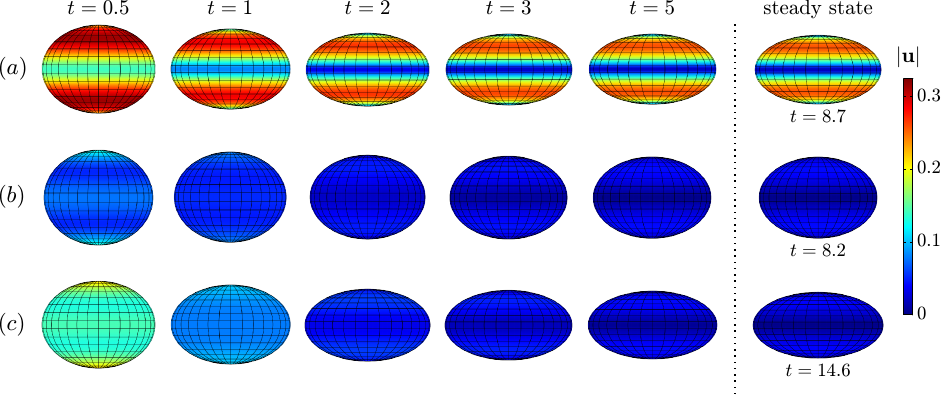}
	\caption{Transient deformation of an oblate drop with
pole-to-equator circulation at
$(R,Q,\lambda)=(10,2,1)$ and $Ca_E=0.27$.
The effects of surface viscosities on the deformation
dynamics are illustrated for (a) a clean drop
($Bq_\kappa=Bq_\mu=0$), (b) a drop with pure surface
shear viscosity ($Bq_\kappa=0$, $Bq_\mu=10$), and
(c) a drop with pure surface dilatational viscosity
($Bq_\kappa=10$, $Bq_\mu=0$).
The applied electric field is vertical, and the color
indicates the magnitude of the interfacial velocity
$|\mathbf{u}|$. The rightmost column displays the
steady-state shapes and the corresponding times
at which steady state is reached.}
	\label{fig:Snapshots_Oblate}
\end{figure}

Figure~\ref{fig:Snapshots_Oblate} illustrates the transient deformation of the oblate
drop at $Ca_E=0.27$. Starting from an initially spherical
shape, all three drops flatten in the direction perpendicular
to the applied electric field, attaining a substantial
fraction of their final deformation within the first few
dimensionless time units. The clean drop and the drop with
surface shear viscosity alone reach their steady-state shapes
at approximately $t=8.7$ and $t=8.2$, respectively, whereas the
drop with surface dilatational viscosity takes a longer period of time of approximately $t=14.6$ to reach the steady state. A particularly noteworthy feature of Fig.~\ref{fig:Snapshots_Oblate} is that both
surface viscosities substantially suppress the interfacial
flow. In the following subsection, we examine the effects
of surface viscosities on the interfacial flow in more
detail and elucidate how different physical mechanisms contribute to
the observed changes in drop deformation.

\subsection{Remarks on underlying physical mechanisms}
Mandal and Chakraborty~\cite{MandalChakraborty2017} provided physical
insight into the effects of surface shear and dilatational
viscosities on electrohydrodynamic drop deformation in the
small-deformation regime by examining the interfacial flow
and its contributions to the normal stress balance. Here,
we adopt their physical framework and examine its
applicability to finite drop deformations across the
three electrohydrodynamic regimes considered in the
preceding subsections.

Figures~9(a)--9(c) present the polar component of the
steady-state interfacial velocity,
$u_{s,\theta}=\mathbf{u}\cdot\mathbf{e}_\theta$, as a
function of the polar angle $\theta$ for the type
$\mathrm{PR}_\text{A}$, type $\mathrm{PR}_\text{B}$, and oblate drops,
respectively, at the same electric capillary numbers
considered in Figs.~4, 6, and 8. For all three types of
drops, the introduction of either surface shear or
dilatational viscosity substantially suppresses the
interfacial flow. When both surface viscosities are
present, the interfacial flow is further suppressed in
all three cases. We first consider the effect of surface
shear viscosity on drop deformation. In the
small-deformation regime, Mandal and
Chakraborty~\cite{MandalChakraborty2017} attributed the effect
of surface shear viscosity on drop deformation to
the suppression of electrohydrodynamic circulation,
which modifies the contribution of the bulk hydrodynamic
stresses to the normal stress balance. The consequences
of this mechanism for drop deformation depend on the
electrohydrodynamic regime under consideration. For the
type $\mathrm{PR}_\text{A}$ and oblate drops, the
electrohydrodynamic circulation reinforces the deformation
induced by the normal electric stresses. Suppressing
the circulation therefore tends to reduce the magnitude
of drop deformation, consistent with the observations
in Figs.~3 and 7. In contrast, for the type
$\mathrm{PR}_\text{B}$ drop, the electrohydrodynamic circulation
opposes the prolate deformation induced by the normal
electric stresses. Suppressing this circulation weakens
its opposition to drop elongation, consistent with the
enhanced deformation observed in Fig.~5. The
circulation-suppression mechanism thus provides a
qualitative explanation for the contrasting effects of
surface shear viscosity observed at finite deformations
across the three electrohydrodynamic regimes.

The effect of surface dilatational viscosity on drop
deformation is more subtle. As shown in
Figs.~9(a)--9(c), surface dilatational viscosity also
suppresses the electrohydrodynamic circulation, thereby
modifying the contribution of the bulk hydrodynamic
stresses to the normal stress balance. In addition to
this indirect effect, surface dilatational viscosity
contributes directly to the normal stress balance
through the normal component of the surface
dilatational viscous force, which, from Eq.~\eqref{eq:DynamicTension},
can be expressed in dimensionless form as $\mathbf{n}\cdot\mathbf{f}^{\kappa}
=-2HBq_\kappa(\nabla_s\cdot\mathbf{u})$. Following the approach of Mandal and
Chakraborty~\cite{MandalChakraborty2017}, we examine the surface
divergence $\nabla_s\cdot\mathbf{u}$ for the clean drops
in the three electrohydrodynamic regimes [Fig.~9(d)]
to gain physical insight into this contribution.
The sign of the surface divergence indicates whether
the interface locally undergoes expansion
($\nabla_s\cdot\mathbf{u}>0$) or compression
($\nabla_s\cdot\mathbf{u}<0$). Although the introduction
of surface viscosities modifies the interfacial flow
and hence the surface divergence, the clean-interface
results provide insight into the spatial distribution
of interfacial expansion and compression associated
with the different directions of circulation.

For the type $\mathrm{PR}_\text{A}$ drop, the surface divergence
is negative near the poles and positive near the equator,
reflecting local interfacial compression and expansion,
respectively, associated with the equator-to-pole
circulation. For positive mean curvature, the
corresponding normal surface dilatational viscous force
is thus expected to be directed outward near the poles
and inward near the equator. As discussed by Mandal and
Chakraborty~\cite{MandalChakraborty2017}, this contribution to the
normal stress balance tends to promote prolate
deformation. For the type $\mathrm{PR}_\text{B}$ and oblate
drops, the distribution of surface divergence is
reversed [Fig.~9(d)], reflecting local interfacial
expansion near the poles and compression near the
equator associated with the pole-to-equator circulation.
The corresponding normal surface dilatational viscous
force is thus expected to be directed inward near the
poles and outward near the equator. While this mechanism
opposes the prolate deformation of the type
$\mathrm{PR}_\text{B}$ drop, it reinforces the flattening
of the oblate drop.

The effect of surface dilatational viscosity on drop
deformation can therefore be interpreted in terms of
two competing physical mechanisms: the modification of
bulk hydrodynamic stresses through the suppression of
electrohydrodynamic circulation and the direct contribution
of surface dilatational viscous stresses to the normal
stress balance. These two mechanisms tend to modify
drop deformation in opposite directions in all three
electrohydrodynamic regimes considered here. The numerical
results in Figs.~3, 5, and 7 are consistent with the
latter mechanism outweighing the former when surface
dilatational viscosity alone is present, leading to an
enhancement of deformation for the type $\mathrm{PR}_\text{A}$
and oblate drops and a suppression of deformation for
the type $\mathrm{PR}_\text{B}$ drop.

\begin{figure}
	\centering
	\includegraphics[width=1\linewidth]{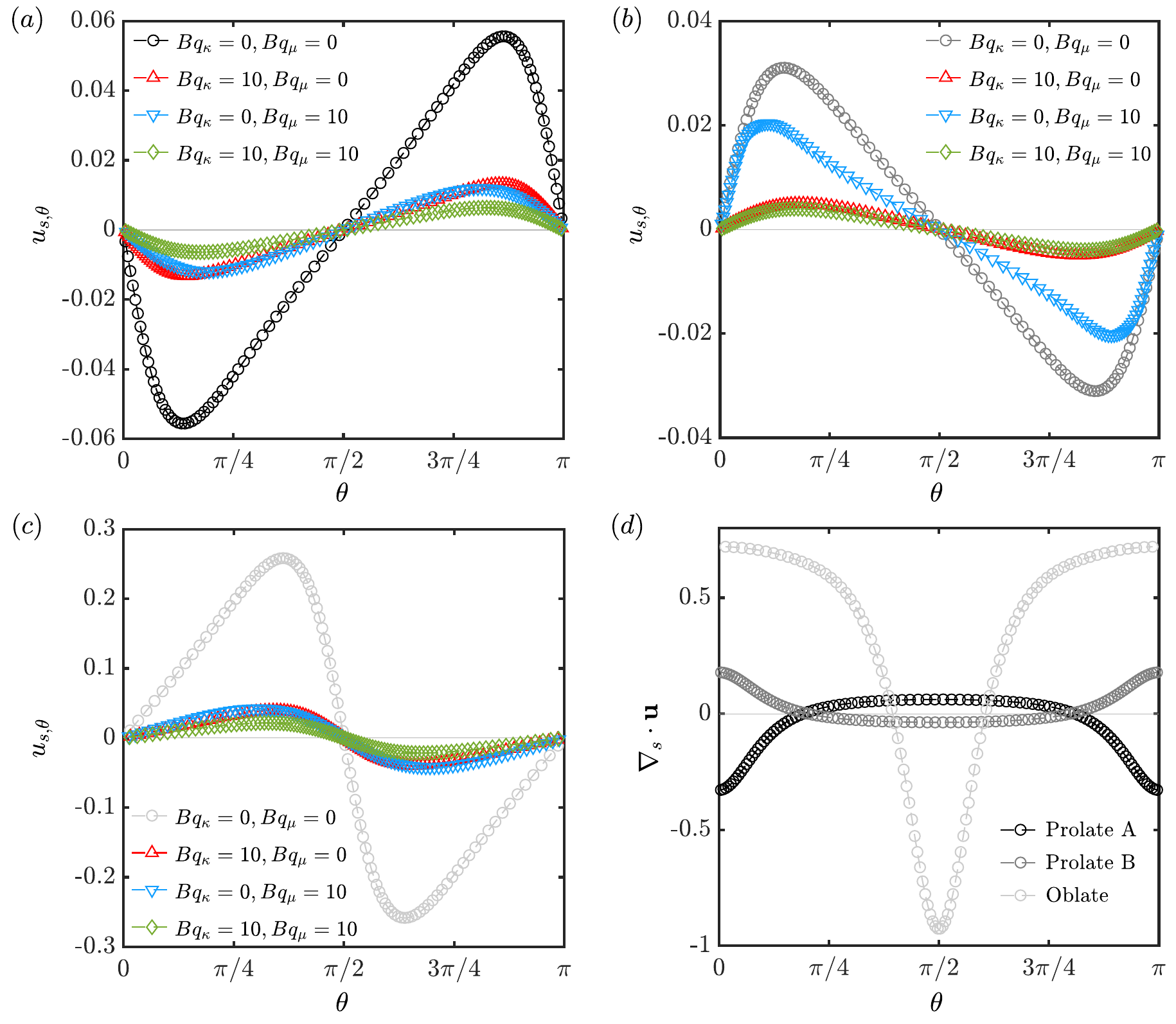}
	\caption{Effects of surface viscosities on the steady-state
interfacial flow in three electrohydrodynamic regimes.
The polar component of the interfacial velocity
$u_{s,\theta}=\mathbf{u}\cdot\mathbf{e}_\theta$
is presented as a function of the polar angle $\theta$
for (a) a type $\mathrm{PR}_A$ drop at
$(R,Q,\lambda)=(0.1,0.1,1)$ and $Ca_E=0.32$,
(b) a type $\mathrm{PR}_B$ drop at
$(R,Q,\lambda)=(0.04,50,1)$ and $Ca_E=0.37$, and
(c) an oblate drop at $(R,Q,\lambda)=(10,2,1)$
and $Ca_E=0.27$.
The individual and combined effects of surface viscosities
are illustrated for a clean interface
($Bq_\kappa=Bq_\mu=0$), pure surface dilatational
viscosity ($Bq_\kappa=10$, $Bq_\mu=0$; red),
pure surface shear viscosity
($Bq_\kappa=0$, $Bq_\mu=10$; blue), and the presence
of both surface viscosities ($Bq_\kappa=Bq_\mu=10$; green).
(d) Surface divergence $\nabla_s\cdot\mathbf{u}$ as a
function of $\theta$ for the corresponding clean drops.
The polar angle $\theta$ is measured from the positive
$z$-axis about the surface centroid of the drop, with
$\theta=0$ and $\pi$ corresponding to the poles and
$\theta=\pi/2$ to the equator.
}
	\label{fig:SurfaceFlow_AllCases}
\end{figure}

The competition between these two mechanisms also provides
insight into the generally weaker influence of surface
dilatational viscosity on drop deformation at equal
Boussinesq numbers. Although surface dilatational
viscosity can suppress the electrohydrodynamic circulation
as effectively as, or even more effectively than, surface
shear viscosity [Figs.~9(a)--9(c)], its direct contribution
to the normal stress balance counteracts the effect of
circulation suppression on drop deformation. The relatively
weaker net effect of surface dilatational viscosity may
thus be understood in terms of the partial cancellation
of its two competing mechanisms. This physical picture also provides insight into the
combined effects of the two surface viscosities.
When both viscosities are present, their effects on
suppressing the electrohydrodynamic circulation
reinforce each other, whereas the direct contribution
of surface dilatational viscosity to the normal stress
balance counteracts the effect of circulation suppression
on drop deformation. The inherently competing nature
of the two mechanisms associated with surface dilatational
viscosity may thus account for the dominance of the
effect of surface shear viscosity at equal Boussinesq
numbers, as observed across the three electrohydrodynamic
regimes in Figs.~3, 5, and 7.

Taken together, our numerical results suggest that the
physical mechanisms identified by Mandal and
Chakraborty~\cite{MandalChakraborty2017} in the small-deformation
regime provide a useful framework for interpreting the
effects of surface viscosities on finite drop deformations.
The consideration of different electrohydrodynamic
regimes further reveals that the effects of surface
viscosities on drop deformation depend not simply on
the direction of interfacial circulation, but also on
whether the circulation reinforces or opposes the
deformation induced by the normal electric stresses.

\section{Concluding Remarks}
\label{sec:Conclusions}

The present work represents a first step toward a
systematic numerical investigation to probe the effects
of surface shear and dilatational viscosities on the
finite deformation of prolate and oblate drops across
three electrohydrodynamic regimes. To this end, we employ a three-dimensional spectral
boundary integral formulation that incorporates the
Boussinesq-Scriven constitutive equation for a viscous
interface and fully resolves the evolving drop shape.
Our numerical results
agree well with the small-deformation predictions of
Mandal and Chakraborty~\cite{MandalChakraborty2017} and recover
previous numerical results for clean drops at finite
deformations~\cite{LacHomsy2007}. The present study extends
these investigations by examining the individual and
combined effects of surface shear and dilatational
viscosities on finite deformations of both prolate and
oblate drops across different electrohydrodynamic regimes.

Our numerical results confirm that the opposing effects
of surface shear and dilatational viscosities on drop
deformation predicted by the small-deformation theory
persist at finite deformations, with their respective
roles in enhancing or suppressing deformation depending
on the electrohydrodynamic regime under consideration.
For prolate drops with equator-to-pole circulation and
oblate drops with pole-to-equator circulation, surface
shear viscosity suppresses the magnitude of deformation,
whereas surface dilatational viscosity enhances it.
These effects are reversed for prolate drops with
pole-to-equator circulation. When both surface viscosities
are present at equal Boussinesq numbers, the effect of
surface shear viscosity dominates in all three regimes
considered.
While the small-deformation theory captures
these trends qualitatively, substantial quantitative
differences emerge at larger electric capillary numbers,
highlighting the importance of numerical simulations in
accurately capturing the effects of surface viscosities
at finite deformations. The physical mechanisms identified
by Mandal and Chakraborty~\cite{MandalChakraborty2017} in the
small-deformation regime nevertheless remain a useful
framework for interpreting the deformation responses
across the three electrohydrodynamic regimes at finite
deformations.

The present study isolates the effects of intrinsic
surface viscosities by considering constant surface shear
and dilatational viscosities and neglecting Marangoni
stresses. It would be of interest to examine how these
different interfacial stresses interact in the
electrohydrodynamic deformation of surfactant-laden
drops. Another natural extension of the present work
is to account for charge relaxation and surface-charge
convection, given the substantial influence of surface
viscosities on interfacial flow demonstrated here.
While the present study focuses on the deformation of
an isolated drop, the three-dimensional numerical
formulation developed here is also applicable to the
study of electrohydrodynamic interactions between drops
in both axisymmetric and non-axisymmetric configurations~\cite{mcdougall2026nonlinear,SorgentoneVlahovska2021}.
Investigations of the effects of surface viscosities
on such pairwise interactions are currently underway.
Furthermore, the distinct effects of surface shear and
dilatational viscosities on steady-state deformation
and transient dynamics suggest the possibility of exploiting
electrodeformation as a contactless approach to
characterizing interfacial rheology. We hope that the
present results will spur further theoretical,
numerical, and experimental investigations in these
directions.

\section*{Acknowledgments}
D.D acknowledges support from the Leverhulme Research Project Grant (RPG-2026-185). Y.N.Y ~acknowledges support from the National Science Foundation (DMS-1951600 and DMS-2510714) and Flatiron Institute, part of Simons Foundation. O.S.P ~acknowledges partial support from the American Chemical Society Petroleum Research Fund (Grant No. 66541-ND9) and the National Science Foundation (CBET-2323046).

\bibliography{Manuscript_arXiv}

\end{document}